\documentclass[conference]{IEEEtran}

\usepackage{cite}
\usepackage{amsmath,amssymb,amsfonts}
\usepackage{algorithmic}
\usepackage{graphicx}
\usepackage{textcomp}
\usepackage{xcolor}

\newif\iftabcaponeline \tabcaponelinetrue   %
\makeatletter
\iftabcaponeline
\let\@IEEEmakecaptiondefault\@makecaption
\long\def\@makecaption#1#2{\ifx\@captype\@IEEEtablestring
  \footnotesize\bgroup\par\centering\@IEEEtabletopskipstrut{\normalfont\footnotesize #1.}\nobreakspace
  {\normalfont\footnotesize\scshape #2}\par\addvspace{0.5\baselineskip}\egroup\@IEEEtablecaptionsepspace
  \else\@IEEEmakecaptiondefault{#1}{#2}\fi}
\fi
\makeatother

\usepackage[T1]{fontenc}
\usepackage[scaled=0.92]{helvet}  %
\usepackage{courier}
\usepackage{booktabs,multirow,makecell,array}
\usepackage{xspace}
\xspaceaddexceptions{\% \,}   %
\usepackage{tikz}
\usepackage{pifont}   %
\usetikzlibrary{arrows.meta}
\usepackage[hidelinks]{hyperref}
\usepackage[capitalise,nameinlink,noabbrev]{cleveref}
\crefname{figure}{Fig.}{Figs.}
\Crefname{figure}{Fig.}{Figs.}    %
\crefname{table}{Table}{Tables}
\crefname{section}{Section}{Sections}
\Crefname{section}{Section}{Sections}
\graphicspath{{figures/}}

\newcommand{\sysname}{SPINE\xspace}

\newcommand{\pifive}{$\pi_{0.5}$\xspace}
\newcommand{\groot}{GR00T~N1.7\xspace}
\newcommand{\thor}{Thor\xspace}
\newcommand{\orin}{Orin\xspace}
\newcommand{\thorfull}{Jetson AGX Thor\xspace}  %

\newcommand{\Sone}{S1\xspace}             %
\newcommand{\Stwo}{S2\xspace}             %

\newcommand{\timesx}{\unskip$\times$}

\newcommand{\nAlBaseCalm}{91.8\xspace}
\newcommand{\nAlBasePush}{68.3\xspace}
\newcommand{\nAlFastCalm}{93.2\xspace}
\newcommand{\nAlFastPush}{66.0\xspace}
\newcommand{\nAlNoneCalm}{38.0\xspace}
\newcommand{\nAlNonePush}{24.6\xspace}
\newcommand{\nAlOffCalm}{91.5\xspace}
\newcommand{\nAlOffPush}{66.1\xspace}
\newcommand{\nAlRtcsCalm}{75.0\xspace}
\newcommand{\nAlRtcsPush}{50.1\xspace}
\newcommand{\nAoneDdGBps}{256\xspace}
\newcommand{\nAoneJThorHi}{0.69\xspace}
\newcommand{\nAoneJThorLo}{0.60\xspace}
\newcommand{\nAoneNmpFourVkLo}{2.7\xspace}
\newcommand{\nAoneNmpFourVoneHi}{4.6\xspace}
\newcommand{\nAoneNmpKernelFourHi}{7.1\xspace}
\newcommand{\nCapBest}{60\xspace}
\newcommand{\nDfNomStreamPctHi}{37\xspace}
\newcommand{\nDfNomStreamPctLo}{34\xspace}
\newcommand{\nDfPickBufMB}{2\xspace}
\newcommand{\nDfPickHr}{1.25\xspace}
\newcommand{\nEvBoundFour}{59\xspace}
\newcommand{\nEvBppJFour}{0.69\xspace}
\newcommand{\nEvBppMeasFourSevenR}{30--35\xspace}
\newcommand{\nEvBsevenHz}{57\xspace}
\newcommand{\nEvBsixHz}{49\xspace}
\newcommand{\nEvPiFNvBoneR}{18\xspace}
\newcommand{\nEvPiFNvNmpFourR}{217--296\xspace}
\newcommand{\nEvPrivPins}{256\xspace}
\newcommand{\nEvRatioJMeasHi}{8.9\xspace}
\newcommand{\nEvRatioJMeasLo}{3.3\xspace}
\newcommand{\nEvRatioMeasQuantHi}{8.2\xspace}
\newcommand{\nEvRatioMeasQuantLo}{4.3\xspace}
\newcommand{\nEvRatioSusHi}{6.9\xspace}
\newcommand{\nEvRatioSusLo}{3.8\xspace}
\newcommand{\nEvRtBlockUs}{72\xspace}
\newcommand{\nEvRtEdfLateMax}{11\xspace}
\newcommand{\nEvRtEdfUmax}{97\xspace}
\newcommand{\nEvRtKvUs}{124\xspace}
\newcommand{\nEvRtRmLateMax}{100\xspace}
\newcommand{\nEvRtlFpFourPeak}{210\xspace}
\newcommand{\nEvRtlJcall}{0.078\xspace}
\newcommand{\nEvRtlSramMB}{4.1\xspace}
\newcommand{\nEvRtlStreamsMat}{137\xspace}
\newcommand{\nEvSusFour}{50\xspace}
\newcommand{\nEvVecUnits}{24\xspace}
\newcommand{\nFrontBest}{50\xspace}
\newcommand{\nGreenAllTrtMin}{1.17\xspace}
\newcommand{\nGreenEightTrtMax}{1.37\xspace}
\newcommand{\nHandoffMB}{14.6\xspace}
\newcommand{\nMissOvlPct}{99\xspace}
\newcommand{\nMtwoGemmGpuMs}{7.9\xspace}
\newcommand{\nMtwoGemmMemMs}{9.4\xspace}
\newcommand{\nProjOneXGain}{1.21\xspace}
\newcommand{\nSevenBLmGB}{15.2\xspace}
\newcommand{\nSightBlindLate}{4.2\xspace}
\newcommand{\nSightBlindSlow}{11.0\xspace}
\newcommand{\nSightBlindTwoFive}{25.6\xspace}
\newcommand{\nSightChunkLate}{6.1\xspace}
\newcommand{\nSightChunkSlow}{17.4\xspace}
\newcommand{\nSightChunkTwoFive}{31.1\xspace}
\newcommand{\nSightFullGflop}{134\xspace}
\newcommand{\nSightFullLate}{24.2\xspace}
\newcommand{\nSightFullSlow}{27.8\xspace}
\newcommand{\nSightFullTwoFive}{33.4\xspace}
\newcommand{\nSightLrGflop}{39\xspace}
\newcommand{\nSightLrLate}{27.6\xspace}
\newcommand{\nSightLrOffLatePp}{21.4\xspace}
\newcommand{\nSightMeasAloneMs}{118\xspace}
\newcommand{\nSightMeasGreenMs}{198\xspace}
\newcommand{\nSightMeasLr}{31.7\xspace}
\newcommand{\nSightMeasLrGreenPp}{10.4\xspace}
\newcommand{\nSightLrSlow}{31.2\xspace}
\newcommand{\nSightLrTwoFive}{31.7\xspace}
\newcommand{\nSightNCell}{900\xspace}
\newcommand{\nSightOffLate}{6.1\xspace}
\newcommand{\nSightOffSlow}{20.2\xspace}
\newcommand{\nSightOffTwoFive}{31.7\xspace}
\newcommand{\nSightRatioHi}{7.0\xspace}
\newcommand{\nSightRatioJHi}{6.9\xspace}
\newcommand{\nSightRatioJLo}{3.0\xspace}
\newcommand{\nSightRatioLo}{3.8\xspace}
\newcommand{\nSightThorCapHi}{48\xspace}
\newcommand{\nSightThorCapLo}{45\xspace}
\newcommand{\nSimFBoneSevenLo}{25\xspace}
\newcommand{\nSimFBoneTenLo}{47\xspace}
\newcommand{\nSimFBthreeTenLo}{74\xspace}
\newcommand{\nSimFNmpFourTenR}{201--345\xspace}
\newcommand{\nSoneBWHundred}{263\xspace}
\newcommand{\nThFpCapPtwoFiftyFive}{113\xspace}
\newcommand{\nThFpCapPtwoForty}{189\xspace}
\newcommand{\nThFpGradHundred}{10\xspace}
\newcommand{\nThFpMm}{45\xspace}
\newcommand{\nThFpPhundred}{10.9\xspace}
\newcommand{\nThorBW}{256\xspace}
\newcommand{\nAoneJNmpHi}{0.21\xspace}
\newcommand{\nAoneJNmpLo}{0.10\xspace}
\newcommand{\nAoneJBfourLo}{0.56\xspace}
\newcommand{\nAoneJBfourHi}{0.63\xspace}
\newcommand{\nAoneJSwLo}{0.56\xspace}
\newcommand{\nAoneJSwHi}{0.63\xspace}
\newcommand{\nEvBppMeasFourSeven}{30\xspace}
\newcommand{\nEvBfiveScaledLo}{182\xspace}
\newcommand{\nEvBfiveScaledHi}{328\xspace}
\newcommand{\nEvBfiveStwoPctLo}{5\xspace}
\newcommand{\nEvBfiveStwoPctHi}{10\xspace}
\newcommand{\nEvPiRidgeErrPct}{4\xspace}

\DeclareRobustCommand{\cfull}{\tikz[baseline=-0.6ex]\fill (0,0) circle (2.1pt);}
\DeclareRobustCommand{\cnone}{\tikz[baseline=-0.6ex]\draw[line width=0.5pt] (0,0) circle (2.1pt);}
\DeclareRobustCommand{\chalf}{\tikz[baseline=-0.6ex]{\fill (0,-2.1pt) arc (-90:90:2.1pt) -- cycle;
  \draw[line width=0.5pt] (0,0) circle (2.1pt);}}
\newsavebox{\stepbox}
\DeclareRobustCommand{\stepn}[1]{\if V#1\steplet{V}\else
  \sbox{\stepbox}{\scalebox{1.2}{\ding{\numexpr201+#1\relax}}}\raisebox{\dimexpr3.25pt-0.5\ht\stepbox\relax}{\usebox{\stepbox}}\fi}
\newcommand{\steplet}[1]{\tikz[baseline=-3.25pt]\node[circle,fill=black,text=white,inner sep=0pt,minimum size=8.5pt,
  font=\fontfamily{phv}\fontsize{6.7}{7}\selectfont\bfseries] at (0,0) {#1};}

\begin{document}
\bstctlcite{dacbstctl}
\title{{\fontsize{23}{26}\selectfont \sysname: A 3D-Stacked, Private Near-Memory\\Architecture for On-Robot Multi-Rate VLA Inference}\vspace{-9pt}}
\makeatletter
\edef\@IEEENORMtitlevspace{\the\dimexpr\@IEEENORMtitlevspace-12pt\relax}
\edef\@IEEEMINtitlevspace{\the\dimexpr\@IEEEMINtitlevspace-12pt\relax}
\makeatother
\author{\IEEEauthorblockN{Weikai Xu\textsuperscript{*}, Bohan Li, and Yuan Xie}
\IEEEauthorblockA{The Hong Kong University of Science and Technology, Hong Kong\enspace \textsuperscript{*}Corresponding author: eexuweikai@ust.hk}}
\maketitle

\begin{abstract}
Dual-system vision-language-action (VLA) policies pair a slow vision-language model (VLM) as System 2 (\Stwo) with a fast action generator as System 1 (\Sone).
However, running both in parallel on one GPU incurs severe shared-DRAM bandwidth contention even under compute partitioning, stalling \Sone execution and causing deadline misses.
Moreover, each \Sone call is bound by both memory bandwidth and compute to repeatedly stream and process all weights, and merely accelerating \Sone cannot resolve stale visual context between \Stwo updates due to costly per-call recomputation from new images.
To address these challenges, we propose \sysname, a 3D-stacked, private near-memory architecture that partitions memory by rate class, much as the spinal cord closes fast reflex loops without waiting for the brain.
\sysname keeps \Stwo on the GPU and its DRAM, while isolating the weights of \Sone and the context handed off by \Stwo in a private hybrid-bonded 3D-stacked DRAM with dedicated high bandwidth.
Meanwhile, it integrates a dataflow-sized engine of weight-streaming matrix tiles and vector units on the logic die, executing entire \Sone calls locally with deadline-driven multi-head scheduling.
Furthermore, a low-rank visual refresh algorithm is co-designed  to update the handed-off context from new camera frames  on the same engine, eliminating repeated \Stwo computation.
Comprehensive system evaluation using a simulator validated on \thorfull shows that \sysname with visual refresh delivers \nSightRatioLo--\nSightRatioHi\timesx{} the call rate at \nSightRatioJLo--\nSightRatioJHi\timesx{} lower energy per call than baselines, along with up to \nSightLrOffLatePp\% higher success rate on dynamic tasks, indicating its great potential for future embodied AI infrastructure.
\end{abstract}

\section{Introduction}\label{sec:intro}

\begin{figure}[t]
  \centering
  \includegraphics[width=\columnwidth]{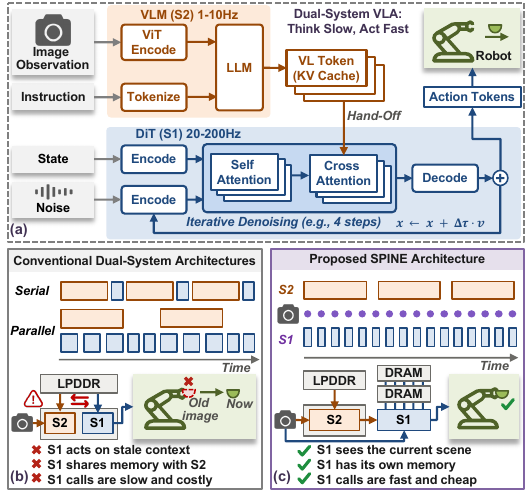}
  \vspace{-20pt}
  \caption{(a) A slow VLM (\Stwo) hands vision-language tokens to a fast action generator (\Sone). (b) Conventional architectures run the two models serially or in parallel; on one onboard computer, \Sone acts
  on stale context, shares memory with \Stwo, and its calls are slow and costly. (c) Proposed \sysname architecture gives \Sone the current
  scene, a memory of its own, and fast, cheap calls.}
  \vspace{-10pt}
  \label{figure1}
\end{figure}

Embodied AI policies are moving toward a dual-system vision-language-action (VLA) design that thinks slowly and acts fast~\cite{helix,fis,hirobot,duocorefs}. 
In such a system (\cref{figure1}a), a vision-language model (VLM) serves as the slow System~2 (\Stwo) to interpret scenes and instructions a few times per second, while a flow-matching or diffusion action generator acts as the fast System~1 (\Sone) to emit robot actions tens to hundreds of times per second.
This split allows robots to combine generalizable high-level reasoning with agile and high-frequency physical control.

Currently, mainstream dual-system VLAs, such as \pifive~\cite{pi05}, GR00T~\cite{gr00t}, and SmolVLA~\cite{smolvla}, execute \Stwo and \Sone serially for every action chunk.
While this ensures fresh VLM context for each chunk without hardware contention, it locks the call rate of \Sone to the latency of \Stwo, slowing robot reactions to scene changes (\cref{figure1}b).
Instead, some recent systems, including Helix~\cite{helix}, DuoCore-FS~\cite{duocorefs}, and RoboDual~\cite{robodual}, run \Sone in parallel with \Stwo at a much higher rate.
To keep \Sone from acting on a stale view of the scene between \Stwo outputs, these systems also make \Sone \emph{sighted} by reading current camera images alongside the robot state and the latest output of \Stwo.

However, running a sighted \Sone and \Stwo in parallel at decoupled rates poses severe challenges to efficient hardware 
implementation on resource-constrained robots.
Although reducing denoising steps and reusing cached features accelerate inference~\cite{onedp,freqpolicy}, running both models in parallel on a single GPU with shared DRAM~\cite{duocorefs,robodual} still incurs bandwidth contention~\cite{gpuinterference}, whereas isolating them with separate GPUs~\cite{helix} or private off-chip DRAM carries substantial interface, area, and energy costs~\cite{uciememory,h2llm}.
We characterize \groot on \thorfull and in closed-loop simulation and identify three challenges.
\textbf{\emph{Challenge 1:}} Partitioning the streaming multiprocessors (SMs) of the GPU between \Sone and \Stwo fails to remove their contention for the shared DRAM.
\textbf{\emph{Challenge 2:}} Even in isolation, \Sone spends comparable time streaming its weights from memory and computing on them, so its calls are simultaneously bandwidth- and compute-bound.
\textbf{\emph{Challenge 3:}} In dynamic scenes, a faster \Sone cannot compensate for stale visual context, yet recomputing cross-attention features from new images on every call is prohibitively costly.

To address these challenges, we propose \textbf{SPINE}, a 3D-\textbf{S}tacked, \textbf{P}r\textbf{I}vate \textbf{N}ear-memory archit\textbf{E}cture for on-robot multi-rate VLA inference (\cref{figure1}c).
Our key insight is to partition memory by rate class, much as the spinal cord (\Sone) closes fast reflex loops without waiting for the brain (\Stwo).
\sysname keeps \Stwo on the host GPU and its DRAM, and gives \Sone a private hybrid-bonded 3D-stacked DRAM that holds its weights and the cross-attention key-value (KV) cache handed off by \Stwo, which removes the weight traffic of \Sone from the shared memory.
A near-memory processing engine on the logic die of the stack executes entire \Sone calls beside the weights, with compute throughput matched to the stack bandwidth.
On the same engine, a lightweight low-rank visual refresh updates this KV cache from new camera frames, keeping the visual context of \Sone current without repeating the computation of \Stwo.
Our main contributions are as follows:
\begin{itemize}
    \item \textbf{Rate-Partitioned Memory Hierarchy:} To eliminate shared-DRAM contention, we move the weights of \Sone and the KV cache handed off by \Stwo to a private hybrid-bonded 3D-stacked DRAM with dedicated high bandwidth, while \Stwo stays on the GPU and its DRAM, making the rate of \Sone independent of \Stwo.
    \item \textbf{Dataflow-Sized Near-Memory Processing Engine:} To overcome the joint bandwidth and compute bound on \Sone, we design a logic-die engine of weight-streaming matrix tiles and vector units that executes entire \Sone calls beside the weights. Dataflow simulation sizes it so that each call finishes with its weight stream, and deadline-driven scheduling shares it among multiple action heads.
    \item \textbf{Co-Designed Low-Rank Visual Refresh Algorithm:} To keep the visual context of \Sone current at low cost, we co-design a low-rank residual refresh with the engine it runs on. It updates the KV cache from current camera frames through precomputed bases at a fraction of the cost of full recomputation, and training-free execution alignment skips actions whose execution time has passed.
    \item Comprehensive system evaluation in a simulator validated on \thor shows that \sysname achieves \nSightRatioLo--\nSightRatioHi\timesx{} higher call rate and \nSightRatioJLo--\nSightRatioJHi\timesx{} lower energy per call than \thor, and gains grow with the size of \Sone. 
    With a delayed \Stwo, the refresh lifts moving-target success by up to \nSightLrOffLatePp\%, showing promise for on-robot multi-rate VLA inference.
\end{itemize}

\section{Background and Motivation}\label{sec:motivation}

\subsection{Dual-System VLA Inference}\label{sec:bg}
\begin{figure}[t]
  \centering
  \includegraphics[width=\columnwidth]{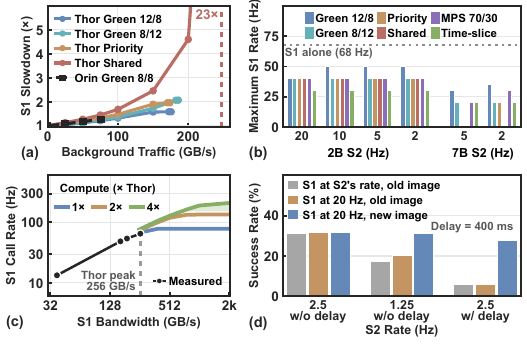}
  \vspace{-20pt}
  \caption{Dual-system VLA bottlenecks. (a) \Sone slowdown under background DRAM traffic. Each curve ends at the
  background's unthrottled bandwidth on its SMs. (b) Highest \Sone rate meeting $\geq$99\% of deadlines, where a
  missing bar means \Sone fails even at 20Hz. (c) Modeled \Sone call rate under bandwidth and compute scaling.
  (d) Moving-target success with stale or refreshed context.}
  \vspace{-10pt}
  \label{fig:motivation}
\end{figure}

\begin{figure*}[t]
  \centering
  \includegraphics[width=\textwidth]{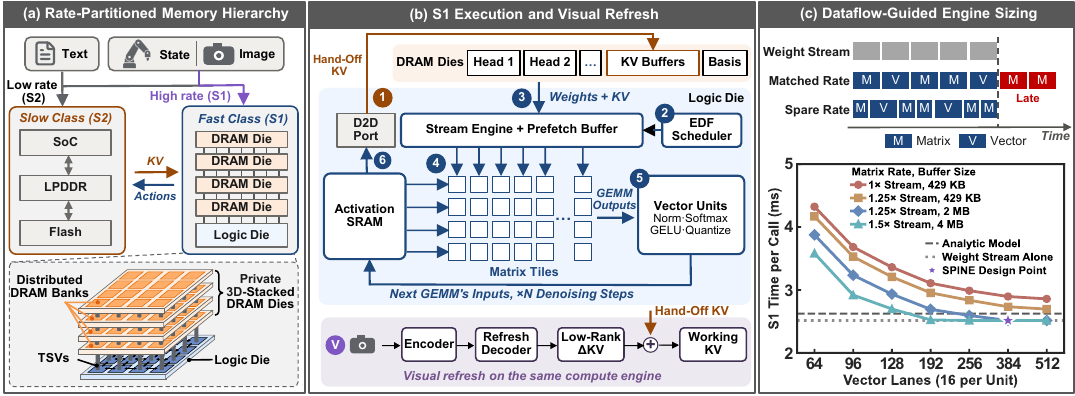}
  \vspace{-20pt}
  \caption{\sysname architecture. (a) Memory hierarchy with a private 3D-stacked DRAM for \Sone. (b) \Sone execution and
  visual refresh (V) on the same engine. (c) Dataflow-guided engine sizing. M/V denote matrix/vector operations, and
  1$\times$ denotes the matrix rate matched to weight bandwidth.}
  \vspace{-15pt}
  \label{fig:arch}\label{fig:spine}
\end{figure*}

A dual-system VLA pairs a slow VLM as \Stwo with a fast action generator as \Sone~\cite{pi0,gr00t,hirobot,fis}.
We study their parallel execution with \groot on \thor, where both models run at decoupled rates as two rate classes while sharing the GPU and one LPDDR5X interface at \nThorBW{}GB/s measured bandwidth.
Each \Sone call consumes the latest \Stwo output to generate an action chunk at the call rate, while the robot executes actions from the previous chunk at the control rate~\cite{rtc,smolvla}.
In our setup, the 32-layer diffusion transformer (DiT) of \groot processes one state token and 40 action tokens across four flow-matching steps.
Although each cross-attention layer projects \Stwo features into keys and values with its own weights, we compute these once per \Stwo output and retain a \mbox{\nHandoffMB{}MB} KV cache as the hand-off to \Sone.
However, coupling such distinct rate classes on shared hardware exposes fundamental system bottlenecks, as characterized next.

\begin{table}[t]
  \centering\footnotesize
  \caption{Design space of memory and compute for \Sone, with each design rated against R1--R5. \cfull/\chalf/\cnone: met,
  partly met, not met.}
  \vspace{-5pt}
  \label{tab:prior}
  \setlength{\tabcolsep}{2.4pt}
  \begin{tabular*}{\linewidth}{@{\extracolsep{\fill}}l l l c c c c c@{}}
    \toprule
    \Sone memory & \Sone compute & References & R1 & R2 & R3 & R4 & R5 \\
    \midrule
    \multirow{3}{*}{Shared} & Processor & \cite{timegraph,memguard,bwlockgpu,corki,deltoris} & \chalf & \cnone & \chalf & \chalf & \cnone \\
     & PIM & \cite{aim,slim,cdpim} & \cnone & \chalf & \cnone & \cnone & \cnone \\
     & Logic die & \cite{h2llm,stratum,hbnpu,chime} & \chalf & \chalf & \chalf & \cnone & \cnone \\
    \midrule
    \multirow{3}{*}{Private} & Processor & \cite{helix,edgedae} & \cfull & \chalf & \chalf & \cnone & \cfull \\
     & PIM & \cite{lpspec,cambriconllm,aif} & \cfull & \chalf & \cnone & \cnone & \cnone \\
     & Logic die & \textbf{\sysname} & \cfull & \cfull & \cfull & \cfull & \cfull \\
    \bottomrule
  \end{tabular*}
  \vspace{-10pt}
\end{table}

\subsection{Workload Characterization and Design Requirements}\label{sec:char}\label{sec:req}

Unlike prior characterizations of single-rate VLAs on edge devices~\cite{vlaperf,vlachar,vlabeyondllm} or server GPU pools~\cite{rosa}, we profile both rate classes running concurrently on one platform to derive key design requirements (R1--R5) in \Cref{tab:prior}.
First, GPU compute partitioning cannot prevent \Sone and \Stwo from contending for the shared DRAM interface.
Even when NVIDIA Green Contexts allocate $a$ SMs to \Sone and $b$ to \Stwo (Green $a$/$b$), \Sone still slows down by \nGreenAllTrtMin--\nGreenEightTrtMax\timesx{} alongside \Stwo, and degrades further under heavier background traffic on both \thor and \orin (\cref{fig:motivation}a).
Even the best-performing configuration sustains a four-step \Sone at only \nFrontBest{}Hz alongside a 2B \Stwo and \nEvBppMeasFourSevenR{}Hz alongside a 7B \Stwo (\cref{fig:motivation}b).
With \nMissOvlPct\% of deadline misses coinciding with \Stwo calls, \Sone demands isolated memory access from \Stwo (R1).

Moreover, even with isolated memory access, \Sone alone can saturate the DRAM bandwidth.
Because each denoising step streams all DiT weights, a four-step \Sone at 100{}Hz demands \nSoneBWHundred{}GB/s, exceeding the entire interface of \thor, while a robot may further deploy one \Sone \emph{head} per limb.
Thus, \Sone memory bandwidth must scale with the call rate, step count, and number of heads (R2).
However, high bandwidth alone yields at most a \nProjOneXGain\timesx{} speedup (\cref{fig:motivation}c), as each weight serves only 41 token rows with \nMtwoGemmGpuMs{}ms of compute against \nMtwoGemmMemMs{}ms of weight streaming on \thor, requiring matched small-row GEMM and vector throughput (R3).
Besides, when multiple heads share roughly \nCapBest calls/s on \thor, deadline-agnostic GPU execution can stall urgent calls behind non-urgent ones, necessitating deadline-driven multi-head scheduling (R4).

Furthermore, even when \Stwo no longer limits how fast \Sone runs, it still limits how often \Sone sees, because \Sone takes no images and reuses the same visual context between \Stwo updates.
On dynamic tasks in LIBERO-Dynamic~\cite{liberodynamic}, such reuse reaches at most \nSightOffSlow\% success with \Stwo at 1.25{}Hz and \nSightOffLate\% under a 400ms delay, whereas current images raise them to \nSightLrSlow\% and \nSightLrLate\% (\cref{fig:motivation}d).
However, processing fresh images adds encoding and refresh overhead to every call, so a four-step \Sone on \thor sustains only \nSightThorCapLo--\nSightThorCapHi{} sighted calls/s alongside a 10Hz \Stwo.
Thus, \Sone needs fresh visual input without repeating \Stwo computation (R5), driving a co-design of architecture, hardware and algorithm to satisfy R1--R5.

\subsection{Prior Work on Dual-System VLA Inference}\label{sec:prior}
Prior work optimizes dual-system VLA inference at different levels. At the algorithm level, caching, reuse and speculative inference reduce inference
cost~\cite{vlacache,specvla,synervla}, while asynchronous execution, delay compensation and direct visual input
address latency and stale observations~\cite{rtc,smolvla,duocorefs,robodual}. They change what the policy computes and
when it acts, but not where its weights reside. At the architecture level, \Sone either shares memory with \Stwo or
has its own (\cref{tab:prior}). With shared memory, GPU partitioning and scheduling~\cite{migchar,timegraph} and bandwidth
regulation~\cite{memguard,bwlockgpu,cavicchioli} divide the DRAM without enlarging it, and VLA
accelerators~\cite{corki,deltoris} still read their weights from it. Host-memory processing in memory
(PIM)~\cite{aim,slim,cdpim} lacks the compute throughput \Sone needs. Hybrid-bonded and monolithic-3D near-memory
processing~\cite{h2llm,threedpath,stratum,hbnpu,atlas,chime} provides both, but holding the entire VLA ties the stack
capacity to the VLM and leaves both rate classes sharing its logic. With private memory, a second
GPU~\cite{helix} or a dedicated accelerator with off-chip DRAM isolates \Sone but pays for bandwidth in pins and energy, as one 100Hz head needs a \nEvPrivPins-bit LPDDR5X interface. FPGA-resident weights~\cite{edgedae} suit only models that fit on
chip, and private in-flash processing~\cite{cambriconllm,aif,lincoln} and PIM ranks~\cite{lpspec}
lack sufficient bandwidth or compute throughput, leaving substantial challenges for multi-rate VLA systems.

\section{\sysname Architecture}\label{sec:design}
\subsection{Architecture Overview}\label{sec:design-overview}
\sysname separates slow VLM inference from fast action generation through a private memory tier (\cref{fig:arch}a).
The host GPU runs \Stwo from host DRAM, while \Sone runs on the logic die of a hybrid-bonded 3D-stacked
DRAM~\cite{sedram20,sedram23}, connected to the host by a UCIe-class link~\cite{ucie}. The stack holds the weights of all action heads, the KV buffers and
the visual-refresh weights and bases, so the repeated weight reads of \Sone avoid the traffic of the VLM (R1) and have
the stack bandwidth to themselves (R2). In the dataflow of \cref{fig:arch}b, \Stwo writes each new hand-off into one
of two alternating buffers~\stepn{1}, so the host updates one while \Sone reads the other. Each \Sone call uses current
camera frames~\stepn{V} to refresh the latest hand-off into a third, working KV buffer, keeping the original for later
calls. At each DiT-block boundary, the runtime selects an action head~\stepn{2}, whose weights the stream engine reads
from the stack through a prefetch buffer~\stepn{3}. Matrix tiles execute GEMMs~\stepn{4} on activations held on the
logic die, and vector units process their outputs~\stepn{5} into the next activations. After the last denoising step,
the action chunk returns to the host~\stepn{6}. \Sone thus runs at its own rate on current frames, without touching
the host DRAM or repeating the computation of the VLM.

\subsection{Near-Memory Action Engine}\label{sec:design-engine}\label{sec:design-sizing}\label{sec:design-runtime}
The engine combines matrix tiles and vector units to sustain weight streaming across the GEMMs of \Sone and the vector
operations between them (R3). Each streamed weight is reused across all 41 token rows, one state token and 40 action
tokens, by feeding six matrix tiles of eight rows each, which cover the token dimension padded to 48 (\cref{fig:arch}b).
The activation SRAM supplies the inputs and each tile accumulates partial sums locally, so all token rows share one
weight stream instead of fetching the weights for each row. The tiles take NVFP4 and FP8 weights and produce FP32
outputs, and the 16-lane vector units perform residual additions, normalization, softmax and GELU, then quantize the
results for the next GEMM. Because normalization and softmax need complete-row reductions that can stall dependent
GEMMs, the engine splits GEMMs along the reduction dimension ($K$-split) within each fused DiT block. Once the row
reductions finish, a GEMM starts on ready input chunks while the vector units produce the rest, and the prefetch buffer
holds incoming weights during vector stalls, so memory transfers overlap with vector computation.

\begin{table}[t]
  \centering\footnotesize
  \caption{\sysname hardware and comparison configurations. 
  }
  \vspace{-5pt}
  \label{tab:spine-memory-link}
  \begin{tabular}{@{}>{\raggedright\arraybackslash}p{0.25\linewidth}@{\hspace{5pt}}>{\raggedright\arraybackslash}p{\dimexpr0.75\linewidth-5pt\relax}@{}}
    \toprule
    \multicolumn{2}{@{}l@{}}{\textbf{\sysname hardware (1GHz)}} \\
    \midrule
    Matrix / vector & \nEvRtlStreamsMat{} $\times$ 6 matrix tiles, \nEvVecUnits{} $\times$ 16 vector lanes \\
                    & Matrix peak: \nEvRtlFpFourPeak{} FP4 TFLOP/s \\
    Memory & 2 / 4GB DRAM at 1TB/s \\
           & \nEvRtlSramMB{}MB SRAM (\nDfPickBufMB{}MB prefetch) \\
    Host link & UCIe-class, \nAoneDdGBps{}GB/s \\
    \midrule
    \multicolumn{2}{@{}l@{}}{\textbf{Comparison configurations}} \\
    \midrule
    Thor meas. & Thor with pre-sliced TensorRT engines \\
    B1 & SM partition: 12 for \Sone, 8 for \Stwo \\
    B2 & Weight slicing, one-time KV layout, persistent kernels \\
    B3 & B2 with ideal DRAM bandwidth partitioning \\
    B4 & B2, 4$\times$ Thor's SMs, 1TB/s shared DRAM \\
    GEMM/Stack-only & Private DRAM, GEMMs on die / all on GPU \\
    GEMM prio./green & GEMMs on logic die, GPU priority / SM split \\
    \bottomrule
  \end{tabular}
  \vspace{-15pt}
\end{table}

We size the engine by the dataflow of a call rather than by peak throughput. In chunk-level simulation
(\cref{fig:arch}c), an engine whose matrix rate matches the weight bandwidth takes
\nDfNomStreamPctLo--\nDfNomStreamPctHi\% longer than the weight transfer alone, because vector operations stall it.
Raising the matrix rate to \nDfPickHr\timesx{} and adding vector lanes and prefetch buffering hides these stalls and
makes a four-step call without visual refresh bandwidth-bound. \Cref{tab:spine-memory-link} lists the resulting
configuration.
Moreover, the runtime is designed to share the engine among heads of different rates (R4). Each head is a periodic task with its period as
deadline, and earliest-deadline-first (EDF) scheduling picks the most urgent ready task at each fused-block boundary
(about \nEvRtBlockUs{}$\mu$s), so urgent heads preempt others between blocks. Each new hand-off adds a
\nEvRtKvUs{}$\mu$s KV-layout task due by the next call that needs it. Calls that miss their start time are dropped, not
queued. Admission control requires $\sum_i C_i/T_i+b/T_{\min}\leq1$, with call time $C_i$, period $T_i$ and
one-block blocking time $b$, and admits violating heads at a lower rate.

\subsection{Low-Rank Visual Refresh}\label{sec:design-sight}
Re-running \Stwo for fresh context is too slow and costly for the rate of \Sone. \sysname instead refreshes the KV cache
directly from new camera frames with a learned low-rank correction (R5) in the factorized form of LoRA~\cite{lora}. A
four-layer decoder predicts a coefficient matrix $C$ with 64 entries per \Stwo token from the \Stwo tokens after
vision-language self-attention, compact-encoder tokens of both cameras at the current and \Stwo-observed frames, and the
age of the hand-off. For cross-attention block $b$, the keys become $K_b^{\mathrm{new}}=K_b+CB_b^K$, and likewise for
values. The precomputed $B_b^K$ and $B_b^V$ fold a learned rank-64 basis into the KV projections of each block, so the
self-attention and full KV projections of \Stwo still run once per \Stwo output. The decoder and basis are trained with
flow-matching loss and distance to the current-frame hand-off, with the generator and vision encoder frozen, and the
correction vanishes when the two frames coincide. The refresh runs on the same matrix tiles and vector units as action
generation \stepn{V}.
Camera frames arrive over the host link, and the 3MB of basis products sit beside the head weights. Each call refreshes a working KV buffer that all denoising steps reuse, preserving the original hand-off and adopting new hand-offs only at call boundaries. 
The visual context of \Sone thus stays current at a small part of the cost of re-running \Stwo for efficient compute.

\section{Experimental Setup}\label{sec:method}

\begin{figure}[t]
  \centering
  \includegraphics[width=\columnwidth]{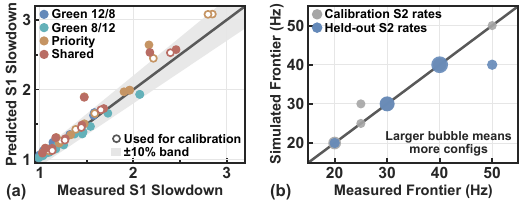}
\vspace{-20pt}
  \caption{Simulator validation on \thor. (a) Contention model, with \Sone next to background DRAM traffic. (b) Calibrated multi-rate simulator.}
  \vspace{-10pt}
  \label{fig:simval}

\end{figure}

Baselines run the TensorRT/NVFP4 action generator of \groot on \thor with one, two or four denoising steps and locked
clocks. \Stwo workloads at the 2B and 7B scales supply the VLM interference, with additional memory-interference tests
on \orin. We measure the cost of visual refresh by attaching the refresh module to a synthetic \Sone workload on \thor
and scaling the rates to the real generator. For task success, we run the fine-tuned \groot policy on the ten
LIBERO-10 tasks and their LIBERO-Dynamic variants~\cite{liberodynamic} at 20Hz with 16-action chunks. Each result pools
two seeds over about 400 and \nSightNCell{} episodes, respectively, and Dynamic covers target speeds of 3, 6 and
9cm/s. Refresh runs use a frozen DINOv2-S encoder~\cite{dinov2}, and \pifive~\cite{pi05} checks that the performance
models carry over to another policy.

We compare \sysname, configured as in \cref{tab:spine-memory-link}, against simulated alternatives and the measured
\thor baseline, whose dynamic energy comes from its board power rails. 
All simulated results come from our \thor-calibrated simulator, validated on held-out measurements (\cref{fig:simval}), in which a per-kernel model times every kernel of an \Sone call on the GPU or the logic die, a contention model slows \Sone under concurrent DRAM traffic, and an event-driven multi-rate simulator runs \Sone and \Stwo at their rates and records missed deadlines. 
Chunk-level dataflow simulation sizes the engine, and Ramulator~2.1 models DRAM timing~\cite{ramulator2}.
The modeled engine has 4\timesx{} the effective GEMM throughput of \thor on \Sone, close to the rate matched to the 1TB/s weight stream and below that of the engine sized in \cref{sec:design-sizing}, so the modeled rates are conservative. 

For hardware, we verify the matrix and vector RTL against reference models and estimate area and power with Yosys/ABC
synthesis, OpenROAD physical design and OpenRCX extraction in the predictive ASAP7 7nm PDK at the typical corner and
0.7V~\cite{asap7}, using gate-level simulation of routed netlists. Controller and NoC costs are scaled from
ATLAS~\cite{atlas}, and SRAM uses ASAP7 fakeram macros.

\begin{table}[t]
  \centering\footnotesize
  \caption{\groot success rate (\%) on LIBERO-10 (\Stwo at 2.5Hz) and LIBERO-Dynamic. Dist.: mid-episode target push.}
  \vspace{-5pt}
  \label{tab:closedloop}
  \setlength{\tabcolsep}{3pt}
  \begin{tabular*}{\linewidth}{@{\extracolsep{\fill}}l@{\hspace{3pt}}c@{\hspace{8pt}}rrrrr@{}}
    \toprule
     &  & \multicolumn{2}{c}{LIBERO-10} & \multicolumn{3}{c@{}}{LIBERO-Dynamic (\Stwo)} \\
    \cmidrule(lr){3-4}\cmidrule(l){5-7}
    Method & \Sone (Hz) & Static & Dist. & 2.5Hz & 1.25Hz & Late \\
    \midrule
    Generate on \Stwo updates & \Stwo rate & \nAlBaseCalm & \nAlBasePush & \nSightChunkTwoFive & \nSightChunkSlow & \nSightChunkLate \\
    \midrule
    \multicolumn{7}{@{}l@{}}{Cached context} \\
    \hspace{0.5em}No alignment & 10 & \nAlNoneCalm & \nAlNonePush & -- & -- & -- \\
    \hspace{0.5em}RTC & 10 & \nAlRtcsCalm & \nAlRtcsPush & -- & -- & -- \\
    \hspace{0.5em}Time alignment & 10 & \nAlOffCalm & \nAlOffPush & -- & -- & -- \\
    \hspace{0.5em}Time alignment & 20 & \nAlFastCalm & \nAlFastPush & \nSightOffTwoFive & \nSightOffSlow & \nSightOffLate \\
    \midrule
    \multicolumn{7}{@{}l@{}}{Visual refresh} \\
    \hspace{0.5em}Refresh without images & 20 & -- & -- & \nSightBlindTwoFive & \nSightBlindSlow & \nSightBlindLate \\
    \hspace{0.5em}Full refresh & 20 & -- & -- & \nSightFullTwoFive & \nSightFullSlow & \nSightFullLate \\
    \hspace{0.5em}\textbf{Low-rank refresh (ours)} & 20 & -- & -- & \nSightLrTwoFive & \nSightLrSlow & \nSightLrLate \\
    \bottomrule
  \end{tabular*}
  \vspace{-10pt}
\end{table}

\begin{figure}[t]
  \centering
  \includegraphics[width=\columnwidth]{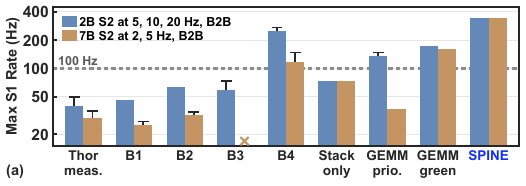}\\[-3pt]
  \includegraphics[width=\columnwidth]{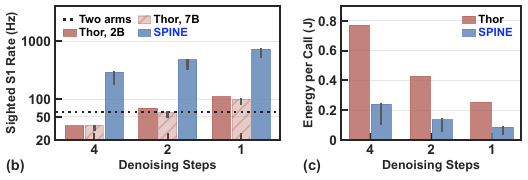}
  \vspace{-20pt}
  \caption{(a) Four-step \Sone rates without refresh, minimum (bar) to maximum (cap) over the \Stwo settings in the
  legend (B2B: back-to-back), $\times$: unmet \Stwo rate. (b, c) With refresh, rate beside a 10Hz 2B or 5Hz 7B \Stwo
  (dotted: two 30fps heads) and dynamic energy per call. Thor is measured, others simulated.}
  \label{fig:eval-perf}
  \vspace{-10pt}
\end{figure}

\section{Evaluation}\label{sec:eval}
We carry out a comprehensive system evaluation of \sysname. It covers the success rate on dynamic embodied tasks with a slow or late VLM,
the call rate and energy against \thor and alternative designs, the sources of the speedup and multi-head scheduling,
the area, energy and temperature of the hardware, and a comparison with prior state-of-the-art designs.

\subsection{Task Success Rate}\label{sec:closedloop}
When \Sone repeatedly generates chunks from cached \Stwo context, executing each chunk from its first action repeats
motions meant for an earlier time. Time alignment skips initial actions by the age of the \Stwo input image, and
real-time chunking (RTC)~\cite{rtc} keeps the actions scheduled during inference and regenerates the rest, but both
leave the visual context unchanged. With time alignment, a 20Hz \Sone reaches only \nSightOffSlow\% success on
LIBERO-Dynamic with \Stwo at 1.25Hz and no delay, and \nSightOffLate\% with \Stwo at 2.5Hz and a 400ms output delay
(\cref{tab:closedloop}). Our refresh raises these to \nSightLrSlow\% and \nSightLrLate\% ($p<0.001$), whereas
the module without image inputs reaches only \nSightBlindSlow\% and \nSightBlindLate\%, so the gain comes from
fresh visual information. Compared with full refresh, which recomputes the KV cache from refreshed
features, low-rank refresh cuts the refresh computation from \nSightFullGflop to \nSightLrGflop{}GFLOP per call and
stays within 3.4\% in success in all three \Stwo conditions.
SM partitioning also slows \Stwo, since Green 12/8 beside a 20Hz \Sone raises the latency of the 7B \Stwo on \thor from
\nSightMeasAloneMs{}ms, as when it runs alone on the GPU in \sysname, to \nSightMeasGreenMs{}ms. With \Stwo at 5Hz and
these latencies, \sysname with refresh reaches \nSightMeasLr\% success, \nSightMeasLrGreenPp\% above SM partitioning.

\begin{table}[t]
  \centering\footnotesize
  \caption{\Sone rates and speedups over Thor without refresh.}
  \vspace{-5pt}
  \label{tab:dac-steps}
  \setlength{\tabcolsep}{3pt}
  \begin{tabular*}{\linewidth}{@{}l@{\extracolsep{\fill}}ccccc@{}}
\toprule
 & \multicolumn{3}{c}{\Sone rate (Hz)} & \multicolumn{2}{c}{Speedup ($\times$)} \\
\cmidrule(lr){2-4}\cmidrule(l){5-6}
Steps & Thor, 2B & Thor, 7B & \sysname, 2B/7B & 2B & 7B \\
\midrule
1 & 195 & 145--165 & 745--1182 & 3.8--6.1 & 4.5--8.1 \\
2 & 100 & 80--85 & 402--638 & 4.0--6.4 & 4.7--8.0 \\
4 & 50 & 42--47 & 201--345 & 4.0--6.9 & 4.3--8.2 \\
\bottomrule
\end{tabular*}

  \vspace{-10pt}
\end{table}

\begin{figure}[t]
  \centering
  \includegraphics[width=\columnwidth]{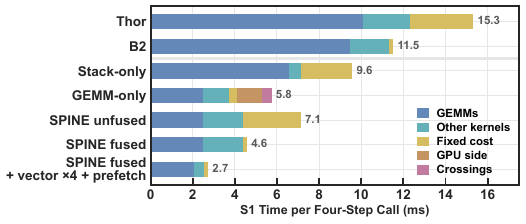}
  \vspace{-15pt}
  \caption{Modeled latency breakdown of a four-step \Sone call alone. Thor and B2 follow
  \cref{tab:spine-memory-link}, \sysname variants use 1TB/s and the engine of \cref{sec:method}.}
  \label{fig:dac-ablation}
  \vspace{-15pt}
\end{figure}

\subsection{Performance and Energy}\label{sec:eval-frontier}\label{sec:eval-measured}\label{sec:eval-energy}
\Cref{fig:eval-perf}a compares four-step \Sone rates without visual refresh. Stack-only provides private memory but
leaves execution on the GPU, and B4 adds compute and shared bandwidth yet falls under the larger \Stwo workload.
\sysname pairs memory isolation with whole-call execution, so private memory protects repeated weight reads from
\Stwo traffic and local execution avoids returns to the host GPU, sustaining high \Sone rates beside both \Stwo
scales. Across one, two and four steps (\cref{tab:dac-steps}), simulated \sysname rates are
\nEvRatioSusLo--\nEvRatioSusHi\timesx{} the measured rates of \thor with the 2B \Stwo and
\nEvRatioMeasQuantLo--\nEvRatioMeasQuantHi\timesx{} under 7B FP8/NVFP4 traffic. Each \sysname range spans engine
variants, from fused DiT blocks with the vector throughput of \thor and no weight prefetch to the complete engine.

With visual refresh, \sysname keeps this advantage at every step count (\cref{fig:eval-perf}b) and, after scaling
synthetic \thor measurements to the real \groot generator, remains \nSightRatioLo--\nSightRatioHi\timesx{} faster,
including the encoder, refresh decoder and KV update. Keeping repeated weight reads on short logic-to-DRAM connections
also lowers energy per call (\cref{fig:eval-perf}c). Analytic and RTL-based estimates give
\nEvRatioJMeasLo--\nEvRatioJMeasHi\timesx{} less dynamic energy per call than measured \thor execution without refresh
and \nSightRatioJLo--\nSightRatioJHi\timesx{} with refresh. Scaling the shared memory does not close this gap, as B4, a
larger GPU on 1TB/s shared DRAM, still spends \nAoneJBfourLo--\nAoneJBfourHi{}J per four-step call without refresh,
against \nAoneJNmpLo--\nAoneJNmpHi{}J for \sysname, because it streams the weights over an off-chip DRAM interface. Furthermore,
without refitting, our model predicts the roofline ridge of \pifive, where weight streaming and compute take equal
time, within \nEvPiRidgeErrPct\% of the measured value, and \sysname raises its NVFP4 rate
beside a 5Hz VLM from \nEvPiFNvBoneR{}Hz with SM partitioning to \mbox{\nEvPiFNvNmpFourR{}Hz}, showing the generality
of the \sysname architecture.

\begin{figure}[t]
  \centering
  \includegraphics[width=\columnwidth]{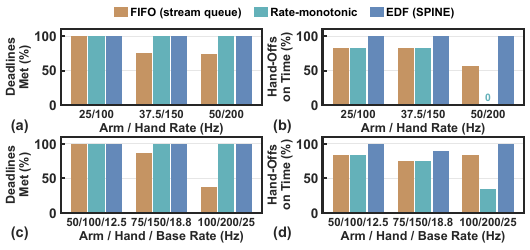}
  \vspace{-20pt}
  \caption{Runtime on \sysname for two arms and a hand (a, b) and an arm, a hand and a mobile base (c, d) as all head
  rates rise to the admission limit. (a, c) Deadlines met by the worst head. (b, d) Hand-offs ready before their call.}
  \label{fig:runtime}
  \vspace{-10pt}
\end{figure}

\begin{table}[t]
  \centering\footnotesize
  \caption{\sysname logic-die estimates at 1TB/s and 1GHz.}
  \vspace{-5pt}
  \label{tab:dac-die}
  \setlength{\tabcolsep}{3pt}
  \begin{tabular*}{\linewidth}{@{\extracolsep{\fill}}clcc@{}}
\toprule
Type & Metric & \makecell{NVFP4\\+ FP8} & \makecell{NVFP4\\only} \\
\midrule
\multirow{5}{*}{\makecell{Area\\(mm$^2$)}} & Matrix tiles & 9.0 & 5.0 \\
 & SRAM & 1.5 & 1.5 \\
 & Vector units & 0.7 & 0.7 \\
 & Mem.\ ctrl., control, NoC & 12.0 & 12.0 \\
 & \textbf{Total} & \textbf{23.2} & \textbf{19.2} \\
\midrule
\multirow{3}{*}{\makecell{Power and\\energy}} & Matrix power, streaming (W) & 22.9 & 16.7 \\
 & Active power (W) & 28.2 & 22.6 \\
 & Energy per \Sone call (mJ) & 78 & 62 \\
\bottomrule
\end{tabular*}

  \vspace{-10pt}
\end{table}

\subsection{Design Analysis}\label{sec:eval-ablation}
\Cref{fig:dac-ablation} breaks down the modeled latency of a four-step \Sone call alone. Fixed cost denotes per-kernel
delays that do not shrink with compute or bandwidth. Stack-only keeps the weights in the stack but runs all kernels on
the host GPU and retains this cost, and GEMM-only moves matrix operations to the logic die but still pays for the
remaining host-GPU operations and transfers over the link. Whole-call execution removes these transfers, yet unfused it
still takes \nAoneNmpKernelFourHi{}ms because each kernel keeps its fixed cost. Fusing each DiT block removes this term
(\nAoneNmpFourVoneHi{}ms), and fourfold vector throughput with weight prefetching reaches \nAoneNmpFourVkLo{}ms by
accelerating non-GEMM operations and overlapping them with weight transfers. Moving computation beside memory is thus
only part of the solution, as per-kernel overhead and non-GEMM operations must shrink too.

\Cref{fig:runtime} evaluates heads with different call rates as their combined demand grows. As shown in \cref{fig:runtime}a and c, FIFO makes fast heads
wait behind longer calls and misses deadlines before the engine is fully used. EDF and rate-monotonic scheduling, which
gives shorter periods higher fixed priority, meet all call deadlines up to \nEvRtEdfUmax\% utilization in the tested
configurations. A call whose new hand-off is not ready still finishes on time with the
previous KV cache, so hand-off timeliness matters separately. As shown in \cref{fig:runtime}b and d, rate-monotonic scheduling can postpone hand-off
preparation behind higher-priority heads, leaving up to \nEvRtRmLateMax\% of hand-offs late, whereas EDF schedules each
hand-off by the deadline of the next call that needs it and limits late hand-offs to \nEvRtEdfLateMax\%.

\subsection{Hardware Implementation}\label{sec:eval-area}
We evaluate the implementation cost of \sysname from its matrix and vector units. Both RTL blocks match their
reference models bit for bit, the matrix tile meets the 1GHz target after detailed routing with no design-rule
violations, and the vector unit after global routing. Scaling these blocks to the complete engine, with SRAM macros and
the memory controller, control and NoC scaled from ATLAS~\cite{atlas}, gives an estimated 23.2mm$^2$ logic die and
78mJ per four-step \Sone call (\cref{tab:dac-die}). HotSpot~7~\cite{hotspot} estimates steady-state temperatures with
each block dissipating its share of this energy at the call rate, plus 10\% leakage and 0.15W of background power per
DRAM die. A \nThFpMm{}mm$^2$ stack with two DRAM dies (2.5GB) dissipates \nThFpPhundred{}W at 100Hz, with at most
\nThFpGradHundred{}\textdegree C between logic and DRAM. With a passive 2K/W heatsink, the sustainable rate is
\nThFpCapPtwoForty{}Hz at 40\textdegree C ambient and \nThFpCapPtwoFiftyFive{}Hz at 55\textdegree C, keeping DRAM
below 85\textdegree C, showing great reliability of \sysname.

\begin{table}[t]
  \centering\footnotesize
  \caption{Benchmark of \sysname against prior approaches.}
  \vspace{-5pt}
  \label{tab:compare}
  \setlength{\tabcolsep}{2pt}
  \begin{tabular*}{\linewidth}{@{\extracolsep{\fill}}lrrr@{}}
    \toprule
     & \multicolumn{2}{c}{\Sone rate (Hz)} & Energy per \\
    \cmidrule(lr){2-3}
    Approach & 2B \Stwo (10Hz) & 7B \Stwo (5Hz) & call (J) \\
    \midrule
    \groot on Thor & \nEvSusFour & \nEvBppMeasFourSeven & \nEvBppJFour \\
    \midrule
    SM partitioning~\cite{migchar,timegraph} & \nSimFBoneTenLo & \nSimFBoneSevenLo & \nAoneJThorLo--\nAoneJThorHi \\
    BW regulation~\cite{memguard,bwlockgpu,cavicchioli} & \nSimFBthreeTenLo & $\times$ & \nAoneJSwLo--\nAoneJSwHi \\
    Host-memory PIM~\cite{aim,slim,cdpim} & $\leq$\nEvBsevenHz & $\leq$\nEvBsevenHz & -- \\
    VLA in 3D NMP~\cite{h2llm,stratum} & \nEvBfiveScaledLo--\nEvBfiveScaledHi & No fit & \nAoneJNmpLo--\nAoneJNmpHi \\
    Second GPU~\cite{helix} & $\leq$\nEvBoundFour & $\leq$\nEvBoundFour & \nEvBppJFour \\
    In-flash compute~\cite{cambriconllm,aif} & $\leq$\nEvBsixHz & $\leq$\nEvBsixHz & -- \\
    \midrule
    \textbf{\sysname} & \textbf{\nSimFNmpFourTenR} & \textbf{\nSimFNmpFourTenR} & \textbf{\nEvRtlJcall--\nAoneJNmpHi} \\
    \bottomrule
  \end{tabular*}
  \vspace{-15pt}
\end{table}

\subsection{Comparison with Prior Work}\label{sec:eval-compare}
\Cref{tab:compare} applies one representative work of each class in \cref{tab:prior} to the four-step head of \groot,
using the models of \cref{sec:method}. Approaches that keep the weights of \Sone in host memory stay below 100Hz or
block the host. The second GPU of Helix isolates the head and lets it see, but only at its stand-alone rate and with a
second memory system. A 3D stack holding the whole VLA gives a 2B VLM
\nEvBfiveStwoPctLo--\nEvBfiveStwoPctHi\% of the engine that \sysname keeps for \Sone, cannot fit a 7B one
(\nSevenBLmGB{}GB) and leaves the onboard GPU idle. Overall, only \sysname exceeds 200Hz beside either VLM, at
\nEvRatioJMeasLo--\nEvRatioJMeasHi\timesx{} less energy per call than \thor, a substantial advantage in both throughput
and energy efficiency over all prior approaches.

\section{Conclusion}\label{sec:conclusion}
In this work, we propose \sysname, a 3D-stacked, private near-memory architecture that partitions memory by rate class, isolating the weights of \Sone and the KV cache handed off by \Stwo in a private hybrid-bonded 3D-stacked DRAM.
We further co-design a low-rank visual refresh algorithm that updates the handed-off KV cache from new camera frames, keeping the visual context of \Sone current without repeating the computation of \Stwo.
Evaluation shows that \sysname with visual refresh delivers
\nSightRatioLo--\nSightRatioHi\timesx{} the call rate at \nSightRatioJLo--\nSightRatioJHi\timesx{} lower energy per call than the \thor baseline, along with up to \nSightLrOffLatePp\% higher success rate on dynamic tasks, indicating its
potential for efficient on-robot multi-rate VLA inference.

\bibliographystyle{IEEEtran}
\bibliography{references}
\end{document}